\documentclass[runningheads]{llncs}

\usepackage[T1]{fontenc}
\usepackage{newtxtext}
\usepackage[varvw]{newtxmath}

\usepackage{amsmath}
\usepackage{amsfonts}

\usepackage{amsthm}

\usepackage[ruled,lined,linesnumbered,vlined]{algorithm2e}

\SetCommentSty{mycommfont}
\DontPrintSemicolon %

\SetKwProg{Fn}{Function}{:}{}

\usepackage{amsmath}
\usepackage{amsfonts}
\usepackage{amsthm}
\usepackage{balance}
\usepackage{enumitem}
\usepackage{graphicx}
\usepackage{listings}
\usepackage{multicol}
\usepackage{multirow}
\usepackage{subcaption}
\usepackage{url}
\usepackage{xspace}
\usepackage{xcolor}
\usepackage{tcolorbox}
\usepackage{colortbl}
\usepackage{siunitx}
\newcommand{\mypercent}[1]{\SI{#1}{\percent}}

\usepackage{tikz}
\usepackage{pgfplots}
\newcommand*\circled[1]{\tikz[baseline=(char.base)]{%
    \node[shape=circle,draw,inner sep=0.5pt,
          minimum size=0pt,minimum height=0pt,minimum width=0pt]
      (char) {\upshape\fontsize{0.85em}{0.85em}\selectfont#1};}}
\usetikzlibrary{shapes}
\usetikzlibrary{shapes.geometric}
\usetikzlibrary{arrows.meta, positioning}

\newcommand{\etal}{\mbox{\textit{et al.}}\xspace}

\definecolor{BlindColorTolOne}{HTML}{332288}
\definecolor{BlindColorTolTwo}{HTML}{117733} %
\definecolor{BlindColorTolThree}{HTML}{44AA99}
\definecolor{BlindColorTolFour}{HTML}{88CCEE}
\definecolor{BlindColorTolFive}{HTML}{DDCC77}
\definecolor{BlindColorTolSix}{HTML}{CC6677} %
\definecolor{BlindColorTolSeven}{HTML}{AA4499}
\definecolor{BlindColorTolEight}{HTML}{882255}

\definecolor{BlindColorWongOne}{HTML}{000000} %
\definecolor{BlindColorWongTwo}{HTML}{E69F00}
\definecolor{BlindColorWongThree}{HTML}{56B4E9}
\definecolor{BlindColorWongFour}{HTML}{009E73}
\definecolor{BlindColorWongFive}{HTML}{F0E442}
\definecolor{BlindColorWongSix}{HTML}{0072B2} %
\definecolor{BlindColorWongSeven}{HTML}{D55E00}
\definecolor{BlindColorWongEight}{HTML}{CC79A7}

\newif\ifshowcomments
\showcommentstrue

\definecolor{mygreen}{HTML}{02818a}

\mathchardef\mhyphen="2D

\newcounter{FindingCounter}

\newcommand{\projectname}[1]{\mbox{\textsf{#1}}\xspace} %
\SetKwData{AlgTrue}{true}
\SetKwData{AlgFalse}{false}
\SetKw{AlgBreak}{break}
\SetKw{AlgContinue}{continue}

\newcounter{myUniqueIdCounter}

\makeatletter
\newcommand{\myGetOrAssignID}[1]{%
  \ifcsname myMap@#1\endcsname%
    \csname myMap@#1\endcsname%
  \else%
    \stepcounter{myUniqueIdCounter}%
    \expandafter\xdef\csname myMap@#1\endcsname{\themyUniqueIdCounter}%
    \themyUniqueIdCounter%
  \fi%
}
\makeatother

\newcommand{\anonymizedId}[1]{\ifx\useAnonymizedId\undefined%
  #1%
\else%
  \myGetOrAssignID{#1}%
\fi}

\usepackage{booktabs}
\usepackage{array}
\usetikzlibrary{fit}

\newcommand{\myparagraphTwo}[1]{
  \noindent \textbf{#1.}\enspace
}

\newcommand{\itemParagraphTwo}[1]{
  \noindent \textit{#1.}\enspace
}

\newcommand{\proj}{\projectname{Souffleur}}
\newcommand{\lean}{Lean\xspace}
\newcommand{\mathlib}{Mathlib\xspace}
\newcommand{\llm}{LLM\xspace}
\newcommand{\llms}{LLMs\xspace}
\newcommand{\smt}{SMT\xspace}
\newcommand{\smtlib}{SMT-LIB\xspace}
\newcommand{\smtcomp}{SMT-COMP\xspace}
\newcommand{\zthree}{Z3\xspace}
\newcommand{\cvcfive}{cvc5\xspace}
\newcommand{\bitwuzla}{Bitwuzla\xspace}
\newcommand{\vampire}{Vampire\xspace}
\newcommand{\dafny}{Dafny\xspace}
\newcommand{\zelkova}{Zelkova\xspace}
\newcommand{\alivetwo}{Alive2\xspace}
\newcommand{\llvm}{LLVM\xspace}
\newcommand{\sledgehammer}{Sledgehammer\xspace}
\newcommand{\leansmt}{Lean-SMT\xspace}
\newcommand{\laurel}{Laurel\xspace}
\newcommand{\lemur}{Lemur\xspace}
\newcommand{\llmfourind}{LLM4Ind\xspace}
\newcommand{\trivet}{Trivet\xspace}
\newcommand{\machsmt}{MachSMT\xspace}
\newcommand{\alethe}{Alethe\xspace}

\newcommand{\gptsol}{GPT-6.2-Sol\xspace}
\newcommand{\sonnet}{Claude Sonnet 5.5\xspace}

\newcommand{\route}[1]{\textsf{#1}\xspace}

\newcommand{\solverUnsat}[1]{\mathsf{S}_{\bot}(#1)}
\newcommand{\solverSat}[1]{\mathsf{S}_{\top}(#1)}
\newcommand{\leanProves}[2]{#1 \vdash_{\mathsf{L}} #2}
\newcommand{\leanModel}[1]{\vdash_{\mathsf{L}} \exists\, #1}
\newcommand{\isUnsat}[1]{#1 \Downarrow \mathsf{unsat}}
\newcommand{\isSat}[1]{#1 \Downarrow \mathsf{sat}}

\lstdefinelanguage{SMTLIB}{
  morekeywords={set-logic,declare-fun,declare-const,assert,check-sat},
  alsoletter={-},
  sensitive=true,
  morecomment=[l]{;},
}
\lstdefinelanguage{LeanProof}{
  morekeywords={lemma,theorem,have,let,by,intro,exact,rw,simp,simpa,only,at,ring,omega,unfold,induction,with,obtain,class,where,def},
  alsoletter={_},
  sensitive=true,
  morecomment=[l]{--},
}
\lstdefinestyle{paper}{
  basicstyle=\scriptsize\ttfamily,
  keywordstyle=\bfseries,
  commentstyle=\itshape,
  stringstyle=,
  columns=fullflexible,
  keepspaces=true,
  escapechar=,
  mathescape=true,
  frame=single,
  framerule=0.3pt,
  xleftmargin=2pt,
  xrightmargin=2pt,
  aboveskip=2pt,
  belowskip=2pt,
}

\newcommand{\SmtlibFiles}{450,472\xspace}
\newcommand{\SmtlibLogics}{89\xspace}
\newcommand{\DroppedFpStrings}{5,713\xspace}
\newcommand{\CandidateCount}{34,710\xspace}
\newcommand{\CandidateFamilies}{558\xspace}
\newcommand{\CandidateLogics}{57\xspace}
\newcommand{\CandidateTopTenPercent}{\mypercent{43}\xspace}

\newcommand{\FamilyRatio}{\mypercent{2}\xspace}
\newcommand{\SampledQueries}{1,413\xspace}
\newcommand{\SkippedQueries}{106\xspace}
\newcommand{\SkippedTranslate}{22\xspace}
\newcommand{\SkippedLean}{84\xspace}
\newcommand{\SkippedLarge}{96\xspace}
\newcommand{\FilterSeconds}{24\xspace}

\newcommand{\RemovedEasy}{449\xspace}
\newcommand{\FinalQueries}{858\xspace}
\newcommand{\FinalFamilies}{308\xspace}
\newcommand{\FinalLogics}{54\xspace}

\newcommand{\AgentMinutes}{20\xspace}
\newcommand{\FirstRunSeconds}{10\xspace}
\newcommand{\LlmSubset}{100\xspace}

\newcommand{\SolverCvc}{82\xspace}
\newcommand{\SolverZthree}{46\xspace}
\newcommand{\SolverBitwuzla}{30\xspace}
\newcommand{\SolverVampire}{11\xspace}
\newcommand{\SolverUnion}{128\xspace}
\newcommand{\SolverUnionPercent}{\mypercent{14.9}\xspace}

\newcommand{\BothResolved}{114\xspace}
\newcommand{\ProjOnly}{653\xspace}
\newcommand{\SolversOnly}{14\xspace}
\newcommand{\EitherResolved}{781\xspace}
\newcommand{\EitherPercent}{\mypercent{91.0}\xspace}

\newcommand{\ResolvedQueries}{767\xspace}
\newcommand{\SolverAlone}{30\xspace}
\newcommand{\SolverAloneUnion}{20\xspace}
\newcommand{\SolverAloneSubset}{19\xspace}
\newcommand{\SolverAloneOptions}{three\xspace}
\newcommand{\SolverAloneFirst}{eight\xspace}

\newcommand{\SolverAloneSat}{seven\xspace}
\newcommand{\FilteredRuns}{four\xspace}
\newcommand{\ResolvedPercent}{\mypercent{89.4}\xspace}
\newcommand{\ResolvedSat}{480\xspace}
\newcommand{\ResolvedUnsat}{287\xspace}
\newcommand{\NeverSolvedQueries}{635\xspace}
\newcommand{\NeverSolvedResolved}{568\xspace}
\newcommand{\NeverSolvedPercent}{\mypercent{89.4}\xspace}
\newcommand{\NeverSolvedUnion}{14\xspace}
\newcommand{\SlowQueries}{212\xspace}
\newcommand{\SlowResolved}{191\xspace}
\newcommand{\SlowUnion}{111\xspace}
\newcommand{\NoRunQueries}{11\xspace}
\newcommand{\NoRunResolved}{eight\xspace}
\newcommand{\NoRunUnion}{three\xspace}
\newcommand{\WeightedPercent}{\mypercent{92.6}\xspace}
\newcommand{\PerFamilyPercent}{\mypercent{85.8}\xspace}
\newcommand{\WeightedUnion}{\mypercent{11.0}\xspace}
\newcommand{\PerFamilyUnion}{\mypercent{22.9}\xspace}
\newcommand{\SmallQueries}{408\xspace}
\newcommand{\SmallResolved}{405\xspace}
\newcommand{\LargeQueries}{450\xspace}
\newcommand{\LargeResolved}{362\xspace}
\newcommand{\MegaQueries}{32\xspace}
\newcommand{\MegaResolved}{18\xspace}
\newcommand{\MegaUnion}{nine\xspace}
\newcommand{\RouteLeanModel}{114\xspace}
\newcommand{\RouteLeanRefutation}{13\xspace}
\newcommand{\RouteHintUnsat}{251\xspace}
\newcommand{\RouteSmtlibModel}{339\xspace}
\newcommand{\RouteHintSat}{20\xspace}
\newcommand{\LeanAnswers}{475\xspace}
\newcommand{\ModelWithLean}{126\xspace}
\newcommand{\HintWithLean}{222\xspace}
\newcommand{\LeanAnswersPercent}{\mypercent{61.9}\xspace}
\newcommand{\ResolvedMedian}{2.6\xspace}
\newcommand{\ResolvedMean}{4.1\xspace}
\newcommand{\ResolvedNinety}{10.4\xspace}
\newcommand{\ResolvedInFive}{546\xspace}
\newcommand{\ResolvedMedianTurns}{11\xspace}
\newcommand{\AgentHours}{80\xspace}
\newcommand{\TokensIn}{728\xspace}
\newcommand{\TokensRead}{686\xspace}
\newcommand{\PriceInput}{\$2.00\xspace}
\newcommand{\PriceCached}{\$0.10\xspace}
\newcommand{\PriceOutput}{\$10.00\xspace}
\newcommand{\CostTotal}{\$207.16\xspace}
\newcommand{\CostPerQuery}{\$0.24\xspace}
\newcommand{\CostPerResolved}{\$0.27\xspace}
\newcommand{\TokensOut}{5.2\xspace}
\newcommand{\TokenRequests}{14,194\xspace}
\newcommand{\LabelKnown}{161\xspace}
\newcommand{\LabelAgree}{147\xspace}
\newcommand{\LabelConflicts}{14\xspace}
\newcommand{\LabelSpark}{ten\xspace}
\newcommand{\LabelFunc}{two\xspace}
\newcommand{\LabelPeak}{two\xspace}
\newcommand{\ZModels}{339\xspace}
\newcommand{\ZModelsFull}{290\xspace}
\newcommand{\ZModelsPart}{47\xspace}
\newcommand{\ZModelsUnread}{two\xspace}
\newcommand{\ZHintSat}{20\xspace}
\newcommand{\ZAloneOwn}{one\xspace}
\newcommand{\ZAloneModel}{four\xspace}
\newcommand{\ZAloneUnread}{two\xspace}

\newcommand{\AnswersNoLean}{292\xspace}
\newcommand{\AnswersPartLean}{348\xspace}
\newcommand{\AnswersAllLean}{127\xspace}
\newcommand{\HintsSolverProvable}{52\xspace}

\newcommand{\LlmGpt}{91\xspace}
\newcommand{\LlmSonnet}{71\xspace}

\newcommand{\LlmGptOnly}{20\xspace}
\newcommand{\LlmNone}{nine\xspace}
\newcommand{\LlmSonnetLean}{30\xspace}
\newcommand{\LlmGptLean}{18\xspace}

\newcommand{\CoverageSampled}{1,627\xspace}
\newcommand{\SoundnessSatLabelled}{513\xspace}

\makeatletter
\@ifclassloaded{acmart}{}{\usepackage[T1]{fontenc}}
\@ifpackageloaded{hyperref}{}{\usepackage[hidelinks]{hyperref}}
\makeatother

\usepackage{cleveref} %

\Crefname{algocf}{Algorithm}{Algorithms}
\crefname{algocf}{Algorithm}{Algorithms}

\Crefname{algorithm}{Algorithm}{Algorithms}
\crefname{algorithm}{Algorithm}{Algorithms}

\crefname{appendix}{Appendix}{Appendices}
\Crefname{appendix}{Appendix}{Appendices}

\Crefname{figure}{Figure}{Figures}
\crefname{figure}{Figure}{Figures}

\crefname{listing}{Listing}{Listings}
\Crefname{listing}{Listing}{Listings}

\Crefname{table}{Table}{Tables}
\crefname{table}{Table}{Tables}

\crefname{thm}{Theorem}{Theorems}
\Crefname{thm}{Theorem}{Theorems}

\crefname{definition}{Definition}{Definitions}
\Crefname{definition}{Definition}{Definitions}

\crefname{lemma}{Lemma}{Lemmas}
\Crefname{lemma}{Lemma}{Lemmas}

\crefname{corollary}{Corollary}{Corollaries}
\Crefname{corollary}{Corollary}{Corollaries}

\crefname{proof}{Proof}{Proofs}
\Crefname{proof}{Proof}{Proofs}

\crefname{equation}{Equation}{Equations}
\Crefname{equation}{Equation}{Equations}

\crefformat{chapter}{\S~#2#1#3}
\crefmultiformat{chapter}{\S\S~#2#1#3}{ and~#2#1#3}{, #2#1#3}{, and~#2#1#3}

\crefformat{section}{\S~#2#1#3}
\crefmultiformat{section}{\S\S~#2#1#3}{ and~#2#1#3}{, #2#1#3}{, and~#2#1#3}

\makeatletter
\@ifpackageloaded{algorithm2e}{%
  \renewcommand{\algocf@nl@sethref}[1]{%
    \renewcommand{\theHAlgoLine}{\thealgocfproc.#1}%
    \addtocounter{AlgoLine}{-1}\refstepcounter{AlgoLine}\gdef\@currentlabel{#1}%
  }%
}{}
\makeatother
\crefname{line}{line}{lines}
\Crefname{line}{Line}{Lines}
\crefrangeformat{line}{line~#3#1#4--#5#2#6}
\Crefrangeformat{line}{Line~#3#1#4--#5#2#6}

\begin{document}

\title{Resolving Solver-Hard SMT Queries with Large Language Models and Lean}

\author{Xintong Zhou}
\authorrunning{X. Zhou}
\institute{University of Waterloo, Waterloo, Canada\\
\email{x27zhou@uwaterloo.ca}}

\maketitle

\begin{abstract}
Satisfiability modulo theories (\smt) solvers underpin automated verification,
but some queries remain undecided at any practical time limit
because they need reasoning that solver search does not find, such as induction,
a modular argument,
or a satisfying model with an infinite domain.
We present \proj,
which resolves such solver-hard queries by combining the solver,
a large language model (\llm), and the \lean theorem prover,
without trusting the \llm.
The \llm proposes hints and candidate models,
the solver tests and checks them,
and \lean proves only what the solver cannot,
from a single hint to the whole query.
Every answer follows one of four certification routes
that we prove sound for both satisfiable and unsatisfiable answers.
A judge treats each \lean proof as an untrusted program:
it compares the exported proof against the translator's statement
and replays it in the \lean kernel.
On \FinalQueries solver-hard queries from \FinalLogics \smtlib logics,
which no \smtcomp entrant solved in under 60 seconds,
\proj resolves \ResolvedQueries within \AgentMinutes minutes,
including \NeverSolvedResolved queries that no \smtcomp entrant has solved.
A portfolio of state-of-the-art solvers decides \SolverUnion in the same
time.

\end{abstract}

\section{Introduction}
\label{sec:introduction}

Satisfiability modulo theories (\smt) solvers
form the foundation of automated reasoning in formal verification,
from the \dafny program verifier~\cite{dafny} to
translation validation with \alivetwo~\cite{alive2}
and access-policy analysis with \zelkova~\cite{zelkova}.
Although \smt solvers are generally fast and
discharge the vast majority of queries quickly,
a small fraction time out,
leaving satisfiability undecided
and yielding neither a proof nor a counterexample.
Automated verification is also fragile:
a semantically trivial edit can turn a one-second verification
into a timeout,
a phenomenon known as verification instability~\cite{mariposa}.
The cost is real.
In the verified authorization engine of Amazon Web Services,
``most code or environment changes broke at least one proof,
causing delays in deployment by up to 14 days''~\cite{aws-authz}.

Although some queries time out due to combinatorial scale,
in practice,
many timeouts stem not from insufficient solver runtime,
but from missing reasoning steps,
such as an intermediate lemma, an induction scheme,
a quantifier instantiation,
or a nonlinear arithmetic argument.
For a satisfiable query, the solver can also fail to construct a model,
for example one that needs a recursive function over the integers.
Supplying these steps and models has traditionally required
manual intervention.

Large language models (\llms) can supply them.
They propose helper assertions for program verifiers~\cite{laurel},
program invariants~\cite{lemur},
and auxiliary lemmas for inductive definitions~\cite{llm4ind}.
However, an \llm makes mistakes,
and a single wrong step can flip the answer.
For example, the lemma $x \cdot x > 0$ looks plausible
but is false for $x = 0$.
Added to a satisfiable query whose models all have $x = 0$,
it makes the solver report unsat.
If the query is a verification condition,
the program verifier then accepts a program with a bug.
Every step that the \llm proposes therefore needs verification.
The solver itself is not sufficient
for this verification:
a step that it cannot find
is sometimes one that it cannot prove either.
In our evaluation, the solver alone can prove the steps that the \llm
proposed for only \HintsSolverProvable of the \RouteHintUnsat
unsatisfiable queries that \proj resolves with such steps.
We propose to close this gap with \lean~\cite{lean4}.
As an interactive theorem prover,
it offers the deductive capabilities that \smt solvers lack:
a minimal trusted kernel,
the extensive verified library \mathlib~\cite{mathlib},
and dedicated tactics for induction, rewriting, and nonlinear arithmetic.

\myparagraphTwo{\proj}
We present \proj,
which combines the \smt solver, the \llm, and the \lean theorem prover
to resolve solver-hard \smt queries.
When assembling these components in \proj,
our design principle is pragmatic:
instead of delegating everything to the \llm and \lean,
we strive to let the solver finish what it can,
and supply only what it cannot with the \llm and \lean.
The solver still has its strengths.
It handles much of the propositional, linear, and bit-level reasoning
in a query within milliseconds,
and it tells the \llm within seconds whether a proposed step helps.
Every step that the solver takes is one that the \llm
does not have to prove in \lean.
\proj offers three ways to resolve a query,
ordered by how much of it \lean must prove.
First, a \emph{hint},
a formula that the \llm adds to the query,
can let the solver finish.
If the solver then reports sat, the query is sat with no proof at all,
because a model of the query with the hint is a model of the query.
If the solver reports unsat,
the answer holds once each hint that the solver used is proved,
by the solver itself when it can, and otherwise in \lean.
In the query of \cref{subsec:example},
the solver reports unsat and uses two hints:
it proves one itself, and \lean proves the other by induction.
Second, the \llm can write a \emph{candidate model} in \smtlib.
The solver checks each assertion under the candidate model on its own,
and \lean proves only the assertions that the solver cannot check,
such as those that need induction over a recursive function of the model.
Third, when neither works,
the \llm resolves the whole query in \lean,
with a \emph{\lean refutation} (for an unsat query) or a \emph{\lean model} (for a sat query).
Throughout, the \llm works in a loop with the solver and \lean:
it tests hints, checks candidate models, reads why the solver stalls,
and writes \lean proofs against the errors and goals that \lean returns.

\myparagraphTwo{The Trusted Base}
\proj keeps its trusted base small:
the \lean kernel, the translator,
and the solver on the routes that use it.
It trusts neither the \llm nor any code in the \llm's proofs.
Every answer is a \emph{claim} that follows one of four
\emph{certification routes},
inference rules that we prove sound for both answers.
A rule-based translator, and never the \llm,
writes every \lean statement,
and it preserves what \smtlib leaves unspecified, such as division by zero.
A judge treats every \lean proof as an untrusted program:
it compares the exported proof against the translator's statement
and replays it in the \lean kernel.
A wrong hint, model, or proof from the \llm can therefore cost time,
but it cannot produce a wrong answer.

We evaluate \proj on a benchmark set sampled from \smtlib
2025~\cite{smtlib2025}.
No \smtcomp entrant solved any query of the set in under 60 seconds.
We run \cvcfive, \zthree, \vampire~\cite{vampire},
and \bitwuzla~\cite{bitwuzla} for \AgentMinutes minutes
on every query in the logics that each supports.
Together, as the solver baseline,
they decide \SolverUnion of the \FinalQueries queries,
counting a query as decided when any one of them decides it.
Within the same \AgentMinutes-minute time limit,
\proj resolves \ResolvedQueries (\ResolvedPercent)
of the \FinalQueries queries.
This includes \NeverSolvedResolved of the \NeverSolvedQueries queries that
\smtcomp entrants attempted and none solved.
The solver takes part in most of the answers:
\AnswersNoLean answers need no \lean,
\AnswersPartLean need \lean for a part of the query,
and \AnswersAllLean are proved entirely in \lean.

\myparagraphTwo{Contributions}
This paper makes the following contributions:
\begin{itemize}[nosep,leftmargin=*]
  \item \emph{The idea}:
  We propose to
  resolve solver-hard \smt queries by combining the solver, an \llm,
  and \lean,
  where the solver finishes what it can,
  and the \llm and \lean supply only what it cannot,
  from a single hint to the whole query (\cref{sec:approach}).
  \item \emph{A translator from \smtlib to \lean}
  that states both the unsatisfiability and the existence of a satisfying model,
  and preserves what \smtlib leaves unspecified (\cref{subsec:translator}).
  \item \emph{\proj}, a realization of the idea,
  in which the \llm proposes hints, candidate models, and proofs,
  the solver tests and checks them,
  \lean proves the rest,
  and no answer depends on trusting the \llm
  (\cref{subsec:combination,subsec:judge}).
  \item \emph{An evaluation} on \FinalQueries solver-hard queries across
  \FinalLogics \smtlib logics,
  where \proj resolves \ResolvedQueries
  and the solver baseline decides \SolverUnion with the same time limit
  (\cref{sec:evaluation}).
\end{itemize}

\section{Background and Motivating Example}
\label{sec:background}

This section gives the background on \smt solvers and \lean,
fixes the terminology of the paper,
and illustrates \proj on a motivating example.

\subsection{\smt and \lean}
\label{subsec:terminology}

\myparagraphTwo{\smt}
Satisfiability modulo theories (\smt) extends Boolean satisfiability
to first-order formulas interpreted in background theories,
such as integer and real arithmetic, bit-vectors,
and algebraic datatypes.
In the standard input language \smtlib~\cite{smtlib},
a \emph{query} is a finite set $A$ of assertions
over declared sorts, constants, and functions.
A \emph{logic} fixes the theories and the fragment,
such as \texttt{QF\_NIA} for quantifier-free nonlinear integer arithmetic.
The query is \emph{satisfiable} (sat) if some interpretation of the theories
and the declared symbols, called an \emph{\smt model},
satisfies every assertion,
and \emph{unsatisfiable} (unsat) otherwise.
Solvers such as \zthree~\cite{z3} and \cvcfive~\cite{cvc5}
follow the CDCL($T$) architecture~\cite{dpllt}:
a SAT solver searches for a propositional assignment,
and decision procedures for the theories check it
and turn each conflict into a learned clause.
For a sat query, the solver returns an \smt model.
For an unsat query, it can return an \emph{unsat core},
a subset of the assertions that is already unsat.
Quantified assertions are handled by heuristic instantiation,
such as E-matching~\cite{ematching}
and model-based instantiation~\cite{mbqi},
and nonlinear integer arithmetic is undecidable.
On such queries, a solver is incomplete:
it returns \texttt{unknown} or runs out of time.
A solver can try several option configurations in turn,
and its \emph{\smtcomp schedule} is the sequence it runs in the competition.

\myparagraphTwo{\lean}
\lean~\cite{lean4} is an interactive theorem prover (ITP)
based on dependent type theory.
A theorem is a type, and a proof is a term of that type,
which a small kernel checks.
Users rarely write proof terms by hand.
Tactics build them step by step,
such as \texttt{simp} for rewriting, \texttt{omega} for linear integer
arithmetic, \texttt{ring} for ring identities,
\texttt{nlinarith} for nonlinear arithmetic,
and \texttt{induction},
and \lean shows the goals that remain after each step.
A draft can leave a step open with \texttt{sorry},
which \lean accepts with a warning.
\mathlib~\cite{mathlib} provides a large library of formalized mathematics,
from number theory to analysis,
whose lemmas both users and tactics reuse.
A proof can depend on axioms, including the one behind \texttt{sorry},
and the command \texttt{\#print axioms} lists them.

\myparagraphTwo{Complementary Strengths}
\smt solvers and \lean are strong where the other is weak
(\cref{tbl:smt-lean}).
A solver is automatic,
and it decides large combinations of simple facts quickly,
such as thousands of assertions over bit-vectors, linear arithmetic,
and uninterpreted functions.
Its search, however, combines what the query and its heuristics provide.
An argument that needs a new idea,
such as an induction hypothesis, a term absent from the query,
or a step about remainders,
is often beyond it, even when the argument is short.
\lean is the reverse.
It checks any argument that can be formalized,
however deep, with a small trusted kernel.
But every step must be supplied,
and a part that the solver settles in milliseconds,
such as a case analysis over many assertions,
can take a long proof in \lean.
The two therefore suggest a division of work:
the solver does what it does well,
and \lean proves only the steps that the solver cannot find.
What remains is to supply these steps,
which has required an expert and which \proj leaves to an \llm.

\begin{table}[t]
\centering
\caption{The Complementary Strengths of \smt Solvers and \lean}
\label{tbl:smt-lean}
\footnotesize
\setlength{\tabcolsep}{4pt}
\begin{tabular}{@{}l>{\raggedright\arraybackslash}p{44mm}
>{\raggedright\arraybackslash}p{44mm}@{}}
\toprule
& \smt Solver & \lean \\
\midrule
Search & Automatic & Guided step by step, with tactics \\
Strong at & Large combinations of theory facts & Deep arguments: induction,
new terms, nonlinear reasoning \\
Weak at & Quantifiers, induction, nonlinear integer arithmetic (incomplete)
& Scale: every step must be supplied \\
Feedback & A model, an unsat core, or \texttt{unknown} & Remaining goals and
errors \\
Trusted & The whole solver & A small kernel \\
\bottomrule
\end{tabular}
\end{table}

\myparagraphTwo{Solver-Hard Queries}
In this paper, we refer to a query as \emph{solver-hard}
if a fixed \emph{solver baseline} leaves it
undecided within a fixed time limit (\cref{subsec:benchmarks}).
We say that \proj \emph{resolves} a query when its run ends within the time
limit with an answer, sat or unsat, that the check of its route accepts.

\subsection{Motivating Example}
\label{subsec:example}

\Cref{lst:example-query} shows a \texttt{UFDT} query
from \smtlib~\cite{reflection}.
It declares the natural numbers as a datatype
with the constructors \texttt{zero} and \texttt{s}.
Assertions 1--4 define addition and multiplication
by recursion on the first argument.
Assertion 5 negates the commutativity of multiplication,
so the query is unsatisfiable.
None of the \smt solvers in our baseline decides it
within \AgentMinutes minutes (\cref{subsec:benchmarks}).

\begin{figure}[t]
\begin{lstlisting}[language=SMTLIB,style=paper]
(set-logic UFDT)
(declare-datatypes ((nat 0)) (((zero) (s (s0 nat)))))
(declare-fun add (nat nat) nat)
(declare-fun mul (nat nat) nat)
(assert (forall ((y nat)) (= (add zero y) y)))                              ; assertion 1
(assert (forall ((x nat) (y nat)) (= (add (s x) y) (s (add x y)))))         ; assertion 2
(assert (forall ((y nat)) (= (mul zero y) zero)))                           ; assertion 3
(assert (forall ((x nat) (y nat)) (= (mul (s x) y) (add y (mul x y)))))     ; assertion 4
(assert (not (forall ((x nat) (y nat)) (= (mul x y) (mul y x)))))           ; assertion 5
(check-sat)
\end{lstlisting}
\caption{A Solver-Hard Query from \smtlib (Metadata Omitted)}
\label{lst:example-query}
\end{figure}

The argument is an induction on $x$ that needs two lemmas.
The assertions define \texttt{mul} by recursion on its first argument,
so the induction needs the matching facts about the second argument:
$\mathtt{mul}(x, \mathtt{zero}) = \mathtt{zero}$ in the base case,
and $\mathtt{mul}(x, \mathtt{s}(y)) = \mathtt{add}(x, \mathtt{mul}(x, y))$
in the step.
Neither is an instance of an assertion.
Each takes an induction of its own,
and the second also needs two facts about \texttt{add}.
The solver can prove a goal by induction,
but it does not find the lemmas that this induction needs.
\proj resolves the query in three \llm turns and 60 seconds, as follows.

\itemParagraphTwo{\circled{1} Test}
The solver's first run ends without an answer.

\itemParagraphTwo{\circled{2} Propose Hints}
The \llm proposes three \emph{hints}:
$H_1$, $\forall x.\ \mathtt{mul}(x, \mathtt{zero}) = \mathtt{zero}$;
$H_2$, $\forall x\, y.\ \mathtt{mul}(x, \mathtt{s}(y)) =
\mathtt{add}(x, \mathtt{mul}(x, y))$;
and $H_3$, $\forall x.\ \mathtt{add}(x, \mathtt{zero}) = x$.

\itemParagraphTwo{\circled{3} Decide with the Hints}
With the three hints as additional assertions,
the solver reports unsat at once.
Here the solver does the induction of the main argument,
which it does not finish without the hints.
Its unsat core contains $H_1$ and $H_2$ with assertions 3, 4, and 5,
but not $H_3$.
The answer therefore holds once $H_1$ and $H_2$ are proved (\cref{fig:rules}),
and $H_3$ needs no proof.

\itemParagraphTwo{\circled{4} Prove the Hints}
For each of the two hints, the \llm names the assertions that its proof needs,
and the solver tries the hint first.
The solver proves $H_1$ from assertions 1, 3, and 4 by induction,
so $H_1$ needs no \lean proof.
It does not prove $H_2$ from assertions 1--4.
\proj's translator, rather than the \llm,
then states $H_2$ in \lean (\cref{lst:example-proof}).
The four assertions form two structurally recursive definitions,
so the translator turns them into the \lean functions
\texttt{add} and \texttt{mul} (\cref{subsec:translator}),
and $H_2$ becomes the theorem \texttt{goal}.
The \llm writes the rest of the listing.
Its proof shows two facts about \texttt{add} by induction,
$\mathtt{add}(x, \mathtt{s}(y)) = \mathtt{s}(\mathtt{add}(x, y))$
and $\mathtt{add}(y, \mathtt{add}(x, z)) = \mathtt{add}(x, \mathtt{add}(y, z))$,
and then $H_2$ by induction on $x$.
With $H_1$ and $H_2$ proved, the query is resolved.
\lean proves only $H_2$,
the one step that the solver neither finds nor proves.
\proj records a \emph{claim} that contains the two hints,
the \lean proof of $H_2$, and the solver configuration.

\begin{figure}[t]
\begin{lstlisting}[language=LeanProof,style=paper]
inductive SNat where | zero | s (s0 : SNat)
def add : SNat $\to$ SNat $\to$ SNat
  | zero, y => y
  | s x, y => s (add x y)
def mul : SNat $\to$ SNat $\to$ SNat
  | zero, y => zero
  | s x, y => add y (mul x y)
theorem goal : $\forall$ (x y : SNat), mul x (s y) = add x (mul x y)
private theorem add_right_s (x y : SNat) : add x (s y) = s (add x y) := by
  induction x with
  | zero => rfl
  | s x ih => simp only [add, ih]
private theorem add_swap (x y z : SNat) : add y (add x z) = add x (add y z) := by
  induction x with
  | zero => rfl
  | s x ih => simp only [add, add_right_s, ih]
theorem goal := by
  intro x y
  induction x with
  | zero => rfl
  | s x ih =>
    simp only [mul, add, ih]
    exact congrArg s (add_swap x y (mul x y))
\end{lstlisting}
\caption{The \lean Proof of $H_2$}
\label{lst:example-proof}
\end{figure}

\section{Approach}
\label{sec:approach}

\proj combines three parties, each in the role that suits it.
The solver searches and checks.
The \llm proposes what the solver's search does not find:
hints, candidate models, and \lean proofs.
\lean proves what the solver cannot check.
Two components make this combination sound.
The certification routes (\cref{subsec:routes}) define what counts as an answer,
and the translator (\cref{subsec:translator}) defines what each \lean statement
means.

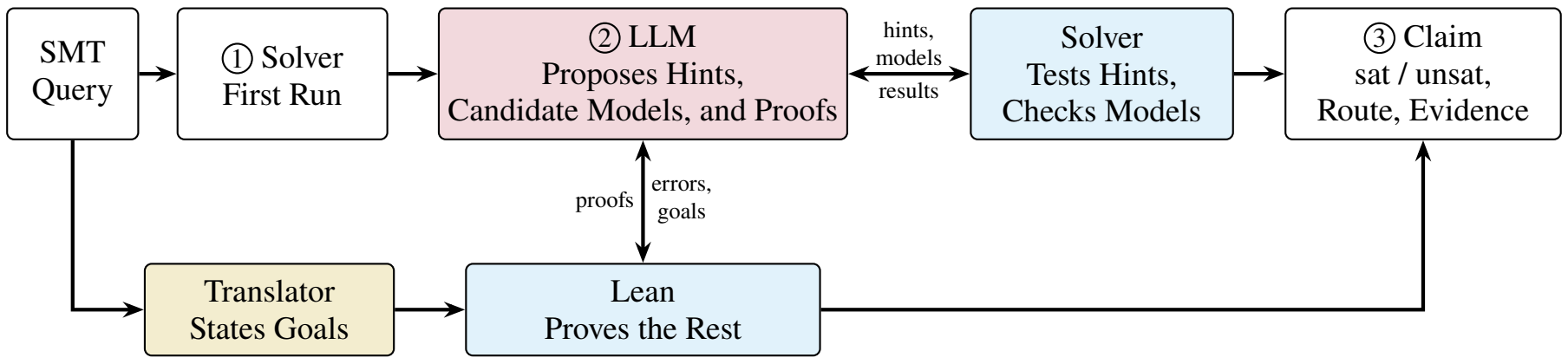
\begin{figure}[t]
\centering
\begin{tikzpicture}[
  font=\scriptsize,
  box/.style={draw, rounded corners=1.5pt, align=center, minimum height=7mm,
  inner sep=2pt},
  top/.style={box, minimum height=10mm},
  party/.style={fill=BlindColorTolFour!25},
  trust/.style={box, fill=BlindColorTolFive!35},
  arrow/.style={-{Stealth[length=1.6mm]}, thick},
  both/.style={{Stealth[length=1.6mm]}-{Stealth[length=1.6mm]}, thick},
  flow/.style={font=\tiny, align=center, inner sep=1.5pt},
]
  \node[top, minimum width=10mm] (query) at (0.5,0) {\smt\\Query};
  \node[top, minimum width=16mm] (first) at (2.1,0) {\circled{1} Solver\\First Run};
  \node[top, minimum width=27mm, fill=BlindColorTolSix!25] (llm) at (4.85,0)
    {\circled{2} \llm\\Proposes Hints,\\Candidate Models, and Proofs};
  \node[top, party, minimum width=20mm] (solver) at (8.35,0)
    {Solver\\Tests Hints,\\Checks Models};
  \node[top, minimum width=21mm] (claim) at (10.8,0)
    {\circled{3} Claim\\sat / unsat,\\Route, Evidence};
  \node[trust, minimum width=19mm] (translator) at (2.0,-1.8)
    {Translator\\States Goals};
  \node[box, party, minimum width=27mm] (lean) at (4.85,-1.8)
    {\lean\\Proves the Rest};

  \draw[arrow] (query) -- (first);
  \draw[arrow] (first) -- (llm);
  \draw[both] (llm) -- (solver)
    node[flow, midway, above] {hints,\\models}
    node[flow, midway, below] {results};
  \draw[arrow] (solver) -- (claim);
  \draw[both] (llm) -- (lean)
    node[flow, midway, left] {proofs}
    node[flow, midway, right] {errors,\\goals};
  \draw[arrow] (query.south) |- (translator.west);
  \draw[arrow] (translator) -- (lean);
  \draw[arrow] (lean.east) -| (claim.south);
\end{tikzpicture}
\caption{Overview of \proj.
The \llm Proposes, the Solver Tests and Checks, and \lean Proves the Rest.
Only Results of the Solver and \lean Establish a Claim}
\label{fig:overview}
\end{figure}

\Cref{fig:overview} shows how \proj resolves a query.
\proj first runs the solver with its \smtcomp schedule for
\FirstRunSeconds seconds \circled{1}.
If the schedule does not decide the query,
the \llm works on it together with the solver and \lean \circled{2}
(\cref{subsec:combination}).
Once a result of the solver or of \lean establishes an answer,
\proj records it as a claim \circled{3}.
The \llm never records a claim itself.

\subsection{Certification Routes}
\label{subsec:routes}

A \emph{claim} is plain data:
an answer (sat or unsat), a \emph{route} that names the kind of evidence,
and the evidence itself.
\Cref{fig:rules} defines the four routes as inference rules over a query $A$.
We write $\solverUnsat{X}$ and $\solverSat{X}$ when the solver reports unsat
and sat on the assertions $X$ under the configuration in the claim.
We write $\leanProves{X}{\varphi}$ when the judge (\cref{subsec:judge})
accepts a \lean proof of the translator's statement that $X$ entails $\varphi$,
and $\leanModel{X}$ when it accepts a proof of the translator's statement
that $X$ has an \smt model.

\begin{figure}[t]
\centering
\small
\[
\frac{\begin{array}{@{}c@{}}
n \ge 0 \qquad \forall i \le n.\ C_i \subseteq A \cup \{\varphi_1,\ldots,\varphi_{i-1}\}
\ \wedge\ \bigl(\solverUnsat{C_i \cup \{\neg\varphi_i\}}
\ \vee\ \leanProves{C_i}{\varphi_i}\bigr)
\\[2pt]
K \subseteq A \qquad \solverUnsat{K \cup \{\varphi_1,\ldots,\varphi_n\}}
\end{array}}{\isUnsat{A}}\;\route{hint}
\]
\[
\frac{\solverSat{A \cup H}}{\isSat{A}}\;\route{hint}
\quad
\frac{\forall a \in A.\ \solverUnsat{\Delta \cup \{\neg a^{W}\}}
\ \vee\ \leanProves{\Delta}{a}}{\isSat{A}}\;\route{smtlib-model}
\]
\[
\frac{K \subseteq A \quad \leanProves{K}{\bot}}{\isUnsat{A}}\;\route{lean-refutation}
\qquad
\frac{\leanModel{A}}{\isSat{A}}\;\route{lean-model}
\]
\caption{The Four Certification Routes.
The \route{hint} Route Has One Rule per Answer:
$\varphi_1,\ldots,\varphi_n$ Are Proved Hints, and $H$ Is a Set of Hints.
$\Delta$ Defines the Query's Symbols With One Interpretation Each,
and $a^{W}$ Is $a$ With the Claim's Witnesses, Which Entails $a$}
\label{fig:rules}
\end{figure}

The routes divide the work between the solver and \lean in different ways.
A \emph{hint} is a formula that the \llm adds to the query:
a claimed consequence of the query,
or any constraint, such as concrete values
or a simple interpretation of a function.
On the \route{hint} route the solver decides the query with hints,
and the answer determines what the hints must satisfy.
A sat answer needs no proof,
because a model of $A \cup H$ is a model of $A$,
whether or not the hints follow from the query.
An unsat answer shows only that the query and the hints are inconsistent,
so every hint that the solver used must be proved
from the assertions of the query and the hints proved before it.
The solver proves a hint by refuting these assertions together with its
negation,
and \lean proves the hints that the solver cannot.
A claim on this route can also have no hints.
The solver then decides the query alone under the configuration in the claim,
or refutes a subset $K$ of its assertions that the \llm chose,
and the answer relies on the solver only.
On the \route{smtlib-model} route,
a candidate model $\Delta$ written in \smtlib defines the declared symbols,
each with exactly one interpretation,
and each assertion is confirmed by the solver or,
when the solver cannot check it,
proved in \lean.
For an assertion that states that something exists,
the claim can give a \emph{witness},
terms for the existential variables,
which turns the assertion into a stronger one, $a^{W}$, that the solver can check
(\cref{subsec:combination}).
Without a witness, $a^{W}$ is $a$.
The other two routes use \lean alone.
A \emph{\lean refutation} (\route{lean-refutation}) is a \lean proof
that assertions of the query are contradictory.
A \emph{\lean model} (\route{lean-model}) is a model written in \lean,
with a \lean proof that it satisfies the query.
\Cref{tbl:routes} lists what each route relies on.

\begin{table}[t]
\centering
\caption{The Certification Routes, Their Answers, and What Each Relies On}
\label{tbl:routes}
\footnotesize
\setlength{\tabcolsep}{3pt}
\begin{tabular}{@{}lc>{\raggedright\arraybackslash}p{44mm}l@{}}
\toprule
Route & Answer & Evidence in the Claim & Relies On \\
\midrule
\route{hint} & unsat & Hints with \lean proofs or solver checks, optional kept assertions, configuration & Solver (\lean, translator for parts) \\
\route{hint} & sat & Hints, configuration & Solver \\
\route{smtlib-model} & sat & Definitions, witnesses, optional \lean proof & Solver (\lean, translator for parts) \\
\route{lean-refutation} & unsat & \lean proof, optional kept assertions & Translator, \lean \\
\route{lean-model} & sat & \lean proof of the sat statement & Translator, \lean \\
\bottomrule
\end{tabular}
\end{table}

\begin{theorem}[Soundness of the Certification Routes]
\label{thm:soundness}
Assume that the solver's sat and unsat answers are correct,
that $\leanProves{X}{\varphi}$ implies $X \models \varphi$,
and that $\leanModel{X}$ implies that $X$ has an \smt model.
If $\isUnsat{A}$ is derivable by the rules of \cref{fig:rules},
then $A$ is unsatisfiable.
If $\isSat{A}$ is derivable, then $A$ is satisfiable.
\end{theorem}

\begin{proof}
We consider each rule.
\route{lean-model} follows directly from the assumptions.
\route{lean-refutation}:
an unsatisfiable subset $K$ makes $A$ unsatisfiable.
\route{hint} with the answer unsat:
by induction on $i$,
every model of $A$ satisfies $\varphi_i$,
since it satisfies $C_i$, and $C_i \models \varphi_i$
either because $C_i \cup \{\neg\varphi_i\}$ is unsatisfiable
or by the assumption on $\leanProves{C_i}{\varphi_i}$.
Hence $A$ and $A \cup \{\varphi_1,\ldots,\varphi_n\}$ have the same models,
and the latter has none,
because its subset $K \cup \{\varphi_1,\ldots,\varphi_n\}$ is unsatisfiable.
\route{hint} with the answer sat: a model of $A \cup H$ is a model of $A$.
\route{smtlib-model}:
once the symbols that $\Delta$ leaves undefined are interpreted,
each symbol that $\Delta$ defines has exactly one interpretation,
so $\Delta$ has a model $\mathcal{I}$.
For each $a \in A$,
either $\Delta \cup \{\neg a^{W}\}$ is unsatisfiable,
so $\mathcal{I} \models a^{W}$ and hence $\mathcal{I} \models a$,
or $\Delta \models a$.
\end{proof}

A wrong choice by the \llm therefore cannot produce a wrong answer.
A hint that does not follow from the query has no proof,
a hint that excludes every model yields no sat answer,
and a candidate model that violates an assertion fails its check,
as does a wrong witness.

\subsection{Translation from \smtlib to \lean}
\label{subsec:translator}

Every \lean judgment in \cref{fig:rules} is about a statement of the translator,
never about a statement of the \llm.
The translator is rule-based and contains no benchmark-specific code.
Its statements are the only ones that count,
whatever a proof file says.

\myparagraphTwo{Two Statements}
For the \emph{unsat statement}, assertions become hypotheses.
If the last assertion has the form $\neg\varphi$,
the conclusion is $\varphi$,
and otherwise it is \texttt{False}:
\begin{lstlisting}[language=LeanProof,style=paper]
theorem goal (h1 : $\llbracket a_1 \rrbracket$) ... (hn : $\llbracket a_n \rrbracket$) : $\llbracket \varphi \rrbracket$
\end{lstlisting}
For the \emph{sat statement},
a class \texttt{Sorts} has a field for each uninterpreted sort (any non-empty
type),
a class \texttt{Model} has a field for each declared symbol,
and the theorem states that such a structure satisfies the query.
\Cref{lst:sat-statement} shows the sat statement of a small query.
A proof of it supplies a concrete \smt model.
For this query, the proof can choose \texttt{Unit} for \texttt{U},
$y + 1$ for \texttt{f}, and the constant $-2$ for \texttt{g}.
A \lean model can also use infinite types such as $\mathbb{N}$,
which the solver cannot always construct.

\begin{figure}[t]
\begin{lstlisting}[language=LeanProof,style=paper]
class Sorts where
  U : Type
  U_nonempty : Nonempty U
class Model [Sorts] where
  g : U $\to$ Int
  f : Int $\to$ Int
  u : U
def query (sorts : Sorts) (model : @Model sorts) : Prop :=
  ($\forall$ (y : Int), f y > y) $\wedge$ f (g u) < 0
theorem goal : $\exists$ (sorts : Sorts) (model : @Model sorts), query sorts model
\end{lstlisting}
\caption{The Sat Statement of a Query With a Sort \texttt{U}, Functions
\texttt{g} and \texttt{f}, a Constant \texttt{u}, and the Assertions
$\forall y.\ f(y) > y$ and $f(g(u)) < 0$}
\label{lst:sat-statement}
\end{figure}

\myparagraphTwo{Preserving \smtlib Semantics}
A translation that fixes an underspecified case would let \lean prove what
\smtlib does not entail.
The translator therefore fixes no value that \smtlib leaves unspecified.
Division by zero becomes an opaque function,
so a proof must hold for every interpretation of it.
A selector applied to the wrong constructor
and an uncovered pattern-match case become symbols of their own,
which the sat statement makes fields of \texttt{Model},
so a \lean model chooses them like any other symbol.
The translator turns equations into a \lean definition only
when they form a structurally recursive definition with exact coverage of the
constructors,
and it keeps all other equations as axioms
that state exactly what the query asserts.
Bit-vector operations follow the exact \smtlib semantics,
including division by zero and shifts.
Floating-point and string operations are abstracted as uninterpreted symbols,
which is sound but incomplete,
and we exclude these logics from the evaluation.

\myparagraphTwo{Validating the Translator}
The translator is part of the trusted base,
so we validate it extensively in three ways.
It translates and compiles all \CoverageSampled queries of a sample
across the \SmtlibLogics \smtlib logics.
Its operators agree with \zthree on random and edge-case inputs,
and unspecified cases remain undecidable in \lean.
\lean automation proves none of the \SoundnessSatLabelled tested queries
labeled sat;
a proof of one would indicate an unsound translation.

\subsection{Combining the Solver, the \llm, and \lean}
\label{subsec:combination}

The \llm receives the query and a report of what the solver did on it.
It then works in a loop:
it proposes a hint, a candidate model, or a proof,
and the solver or \lean returns a result that it can act on.
A result, and never a statement of the \llm, establishes an answer.
\Cref{tbl:division} shows who does what in each of the three ways to resolve
a query.
Following the principle of \cref{sec:introduction},
\proj instructs the \llm to try hints and candidate models
before the whole query in \lean.
\proj needs from the solver only sat and unsat answers and unsat cores,
and the solver feedback below uses its statistics.
A run uses one solver throughout, and the rules of \cref{fig:rules} refer
to it.
Our implementation uses \cvcfive~\cite{cvc5} and also supports
\zthree~\cite{z3}.

\begin{table}[t]
\centering
\caption{Who Does What in the Three Ways to Resolve a Query}
\label{tbl:division}
\footnotesize
\setlength{\tabcolsep}{3pt}
\begin{tabular}{@{}>{\raggedright\arraybackslash}p{17mm}
>{\raggedright\arraybackslash}p{27mm}
>{\raggedright\arraybackslash}p{38mm}
>{\raggedright\arraybackslash}p{33mm}@{}}
\toprule
Way & \llm & Solver & \lean \\
\midrule
Hint & Proposes hints & Decides the query with them, selects the hints to prove by its unsat core, and tries to prove them & Proves the selected hints that the solver cannot \\
\addlinespace
Candidate model & Writes definitions and witnesses & Checks each assertion on its own & Proves the assertions that the solver cannot check \\
\addlinespace
Whole query & Writes a \lean refutation or a \lean model & Reports where its search stalls & Checks the refutation, or that the model satisfies the query \\
\bottomrule
\end{tabular}
\end{table}

\myparagraphTwo{Hints: Propose, Test, Prove}
The meaning of a solver result depends on what the solver ran on,
not on what the \llm intended.
\proj therefore tests hints by the two rules of the \route{hint} route
(\cref{fig:rules}).
It runs the solver on the query with the hints.
Sat resolves the query.
Unsat resolves it only once every hint that the solver used is proved,
so \proj reports the hints in the unsat core.
When the \llm opens the \lean goal of such a hint,
it names the assertions that the proof needs,
and \proj first gives the solver these assertions with the negated hint
for a few seconds.
If the solver reports unsat, the hint is proved, and no \lean goal opens.
If it reports sat, the hint does not follow from these assertions,
and the \llm adds assertions or changes the hint.
Otherwise the \lean goal opens,
and the solver goes on in the background while the \llm writes the proof.
From the solver's report,
the \llm works out which steps are missing
and states them as hints, as many as the gap needs.
It tests them unproved,
and proves them only once a test is unsat.
\lean thus proves only the steps that the solver cannot take,
and the solver does the rest of the proof.
For example,
a query that defines $2^k$ by recursion can need only the hint
$\forall k \ge 0.\ 2^k > k$, which \lean proves by induction.

\myparagraphTwo{Candidate Models: Propose, Check, Prove the Rest}
Finding a model is hard for the solver,
because it must invent every uninterpreted function at once under quantified
axioms.
Checking a given one is not.
\proj replaces the declarations with the candidate model's
definitions and checks each assertion on its own,
by asking the solver to refute its negation.
The top-level universal variables of an assertion become fresh constants,
so most checks are small and ground,
and a failed check reports the values at which the assertion fails.
For an assertion that states that something exists,
the \llm can give a witness.
\proj replaces each existential with the witness's variables
that occurs at a positive position
(under conjunctions, disjunctions, universal quantifiers,
and the conclusion of an implication,
after an equivalence is split into two implications)
by a \texttt{let} that binds the variables to the witness terms.
The result entails the assertion,
and the solver checks it like any other assertion.
The witness is not trusted:
a wrong one only fails its check.
Assertions that the solver cannot check,
typically those that need induction over the candidate model's recursive
functions,
are proved in \lean under the same definitions.
A candidate model can define functions by terms,
sorts by datatypes or built-in sorts,
recursive functions by recursion that terminates
(on an integer counter or on the structure of a datatype),
and arrays by constants and updates.
Each such definition has exactly one interpretation,
as the rule for \route{smtlib-model} requires,
and \proj refuses any other recursive definition.

\myparagraphTwo{The Whole Query in \lean}
A \lean refutation remains for arguments that no hints hand to the solver,
such as counting, witnesses for nested quantifiers,
or an induction on the conjecture itself.
For example, a scheduling query that places twelve operations on eleven
machines needs the pigeonhole principle, which is the whole argument.
On a large query,
the \llm names the assertions that the refutation needs,
the set $K$ of the rule,
and the goal then contains only these assertions and the symbols they use.
A \lean model remains for what \smtlib definitions cannot express,
such as functions as values or a value chosen by an existence proof.
Such a model often satisfies most of a large query trivially.
\proj therefore splits the sat statement into its conjuncts.
Automation attempts each conjunct and its negation,
and \proj reports which conjuncts hold, fail, or remain open.
The \llm repairs the failing ones and proves the open ones,
and \proj assembles the conjuncts into one proof of the sat statement.
The choice of way also affects what an answer relies on:
an unsat answer on the \route{hint} route relies on the solver,
and one on the \route{lean-refutation} route does not (\cref{tbl:routes}).

\myparagraphTwo{Solver Feedback}
When the solver does not decide a test,
\proj reports why each configuration stopped,
the quantifiers instantiated most,
how often each hint was instantiated,
and the time spent per theory.
To attribute instantiations,
\proj renames the bound variables of each quantifier after its assertion.
This feedback guides the \llm's next step:
instantiations concentrated on a few assertions suggest a subset,
whereas few instantiations with the time spent in arithmetic suggest a missing
hint.

\myparagraphTwo{Scripts}
Some proposals take computation:
finding the assertions of a large query that mention a symbol,
searching for a value or a candidate model,
finding a certificate of unsatisfiability such as a cycle or a linear
combination,
or writing text that follows a pattern,
such as a candidate model with many definitions
or a proof with one step per assertion.
For these, the \llm writes a \emph{script},
a Python program that \proj runs on the query.
A script reads the assertions as terms,
and it can run the solver on any text that it builds.
For example, the solver's model of a part of the query
can be the start of a candidate model of the whole.
A script establishes nothing.
Its output is a proposal like any other:
\proj tests and checks the hints, candidate models, and proofs that a script
generates exactly as it does those that the \llm writes itself.
A script can write only its own files,
so it cannot change a goal or a claim.
\lean, in turn, only proves:
\proj rejects a proof that evaluates a program to print values for the \llm,
so the \llm computes in scripts and not in \lean.

\myparagraphTwo{Interactive \lean Proofs}
The translator states every goal,
and the \llm writes only lemmas and the proof.
\lean checks the proof after each edit and returns the errors and the
remaining goals.
A draft can leave steps open with \texttt{sorry}.
Once a proof has no errors and no open steps,
\proj passes it to the judge (\cref{subsec:judge}),
and only the judge's verdict counts.

\subsection{Accepting \lean Proofs}
\label{subsec:judge}

A claim holds only if the premises of its route's rule hold
(\cref{fig:rules}).
The solver's premises are its own results on the assertions that the rule
names.
A \lean premise holds only if the judge accepts the proof.

\myparagraphTwo{The Judge}
A \lean file is also a program,
so the judge takes nothing from an answer's compilation except data.
It builds on \lean's comparator~\cite{comparator} in three steps.
First,
it compiles the translator's statement with \texttt{sorry}
and exports it as a reference.
Second,
it compiles the answer separately and exports the theorem,
its proof term,
and everything they depend on.
Third,
\texttt{lake comparator} reads the two exports,
with none of the answer's code running,
and checks that the statements match,
that the proof uses only permitted axioms,
and that the kernel accepts the proof when it is replayed.
The permitted axioms are \lean's three standard axioms
and the axioms the translator emitted for the query's symbols.
Steps that run compiled code, such as \texttt{native\_decide}, are
therefore rejected.

\myparagraphTwo{Adversarial Proofs}
The test suite of the judge includes answers that use \texttt{sorry},
add an axiom, fake the output of \texttt{\#print axioms} with a macro,
add a false theorem with the kernel check turned off,
redefine \texttt{False} with a local notation,
and overwrite the reference source file during compilation.
The judge rejects all of them.

\myparagraphTwo{Trusted Base}
\proj trusts the \lean kernel,
the translator,
and the solver on the routes that use it (\cref{tbl:routes}).
It does not trust the \llm, its scripts, or any code in an answer.

\section{Evaluation}
\label{sec:evaluation}

We evaluate \proj with the following research questions.
\begin{itemize}[nosep,leftmargin=*]
  \item \textbf{RQ1 (Effectiveness):} How many solver-hard queries does \proj
  resolve, compared with a solver baseline?
  \item \textbf{RQ2 (Routes):} Which certification routes produce the answers,
  and how much of the result needs \lean?
  \item \textbf{RQ3 (\llm Choice):} How do results vary across \llms?
  \item \textbf{RQ4 (Cost):} What time and monetary cost does \proj incur?
\end{itemize}

\subsection{Benchmark Selection}
\label{subsec:benchmarks}

We draw queries from the non-incremental \smtlib 2025 release~\cite{smtlib2025},
which has \SmtlibFiles files in \SmtlibLogics logics.

\myparagraphTwo{Candidate Pool}
A file is a candidate if no entrant of the \smtcomp~\cite{smtcomp} single-query
track from 2018 to 2026 solved it in under 60 seconds.
We exclude floating-point and string logics (\DroppedFpStrings candidates),
which the translator only abstracts.
This yields \CandidateCount candidates in \CandidateFamilies families
and \CandidateLogics logics,
where a family is a bottom-level directory of \smtlib,
following \smtcomp.

\myparagraphTwo{Sampling}
\smtcomp ranks solvers in a division by their number of correct results,
so a larger family should contribute more queries.
Family sizes are highly skewed,
however:
ten families hold \CandidateTopTenPercent of the candidates,
and the median family has four.
We therefore sample \FamilyRatio of each family's candidates at random with a
fixed seed, rounded to the nearest whole number,
with a minimum of two queries per family (or the whole family if it is smaller).
This gives \SampledQueries queries.
We skip the \SkippedQueries queries that the translator cannot translate within
120 seconds (\SkippedTranslate) or whose \lean statement does not compile within
300 seconds (\SkippedLean);
\SkippedLarge of them are files over 1\,MB.
We report the plain count of resolved queries
and a rate weighted by family size,
because the minimum over-represents small families.

\myparagraphTwo{Solver Baseline}
The solver baseline consists of four solvers:
the \smtcomp schedule of \cvcfive~1.4.2,
\zthree~5.3.1,
\bitwuzla~0.9.1 for bit-vector logics,
and \vampire~4.9 with its \smtcomp schedule for quantified logics.
As in \smtcomp, each solver runs alone with 32\,GB of memory,
\vampire on four cores and the others on one.
We remove the \RemovedEasy queries that some solver decides within
\FilterSeconds seconds,
the time limit of the 24-second score of \smtcomp.
The benchmark set is the remaining \FinalQueries queries in \FinalFamilies
families and \FinalLogics logics.
Each solver then runs for \AgentMinutes minutes on every query of the set,
the time limit that we give \proj.
A query counts for the solver baseline if any solver decides it,
which favors the baseline over each solver alone.

\myparagraphTwo{Configuration}
\proj runs each query once with 12 CPUs and 64\,GB of memory,
with a limit of \AgentMinutes minutes, the same as the solvers,
500K new tokens, and 150 \llm turns.
We use \gptsol at medium reasoning effort as the \llm.
Experiments run on a machine with two Intel Xeon Gold 6348 CPUs (112 hardware
threads) and approximately 4\,TB of memory,
using \lean~4.35.0.

\subsection{RQ1: Effectiveness}
\label{subsec:rq1}

\Cref{tbl:final-results} compares \proj with the solver baseline by theory
group.
Within \AgentMinutes minutes,
the solvers decide \SolverUnion of the \FinalQueries queries
(\SolverUnionPercent):
\cvcfive decides \SolverCvc, \zthree \SolverZthree,
\bitwuzla \SolverBitwuzla, and \vampire \SolverVampire.
\proj resolves \ResolvedQueries (\ResolvedPercent):
\ResolvedSat sat and \ResolvedUnsat unsat.
Both resolve \BothResolved queries, with the same answers.
\proj alone resolves \ProjOnly,
the solvers alone decide \SolversOnly,
and together they resolve \EitherResolved (\EitherPercent).
In \SolverAlone of the answers of \proj,
\cvcfive decides the query without a hint:
in \SolverAloneSubset on a subset of the assertions that the \llm chose,
in \SolverAloneOptions under options that the \llm chose,
and in \SolverAloneFirst in the first run of its schedule,
before any \llm turn.
The solver baseline decides \SolverAloneUnion of these \SolverAlone queries.
The provider of the \llm stopped the runs of \FilteredRuns queries with its
content filter, and these queries count as unresolved.
Weighted by family size, the rate of \proj is \WeightedPercent
and that of the solvers \WeightedUnion;
the means over the \FinalFamilies families are \PerFamilyPercent and
\PerFamilyUnion.

We separate the queries by the \smtcomp record.
Of the \NeverSolvedQueries queries that \smtcomp entrants attempted from 2018 to
2026 and none solved, \proj resolves \NeverSolvedResolved (\NeverSolvedPercent),
and the solvers decide \NeverSolvedUnion.
Of the other queries,
some entrant solved \SlowQueries after at least 60 seconds,
of which \proj resolves \SlowResolved and the solvers \SlowUnion,
and no entrant attempted \NoRunQueries,
of which \proj resolves \NoRunResolved and the solvers \NoRunUnion.
\proj resolves \SmallResolved of the \SmallQueries queries with fewer than 30,000
characters, and \LargeResolved of the \LargeQueries others,
including \MegaResolved of the \MegaQueries files over 1\,MB
(the solvers decide \MegaUnion).

\begin{table}[t]
\centering
\caption{Queries Decided by Each Solver, by the Solver Baseline (Any Solver),
and by \proj within \AgentMinutes Minutes.
\bitwuzla Runs on Bit-Vector Logics and \vampire on Quantified Logics}
\label{tbl:final-results}
\footnotesize
\setlength{\tabcolsep}{1.6pt}
\begin{tabular}{@{}lrrrrrrrr@{}}
\toprule
Theory Group & Queries & \cvcfive & \zthree & \bitwuzla & \vampire & Baseline & \proj & Either \\
\midrule
UF, Lin.\ Arith., Arrays (QF) & 66 & 16 & 21 & -- & -- & 26 & 52 & 57 \\
UF, Lin.\ Arith., Arrays (Quant.) & 231 & 8 & 1 & -- & 4 & 11 & 213 & 213 \\
Bit-Vectors (QF) & 75 & 12 & 9 & 26 & -- & 26 & 52 & 59 \\
Bit-Vectors (Quant.) & 43 & 6 & 0 & 4 & 0 & 10 & 34 & 34 \\
Datatypes & 197 & 28 & 6 & -- & 7 & 38 & 180 & 182 \\
Nonlinear Arithmetic (QF) & 119 & 6 & 6 & -- & -- & 10 & 115 & 115 \\
Nonlinear Arithmetic (Quant.) & 127 & 6 & 3 & -- & 0 & 7 & 121 & 121 \\
\midrule
Total & 858 & 82 & 46 & 30 & 11 & 128 & 767 & 781 \\
\bottomrule
\end{tabular}
\end{table}

\myparagraphTwo{Recorded Statuses}
The \llm never sees the status that \smtlib records for a query.
We compare it with the accepted answer.
Of the resolved queries, \LabelKnown have a recorded status of sat or unsat,
and \LabelAgree of the answers agree with it.
The accepted answers contradict a recorded status on \LabelConflicts queries,
each recorded as unsat and resolved as sat,
and we attribute each conflict to the encoding.
In \LabelSpark SPARK verification conditions,
the only axiom on a conversion from integers to bit-vectors uses its result as a
bit index, so its value on larger integers is free.
In \LabelFunc function-equation problems,
the axioms admit functions that the encoding presumably meant to exclude.
In \LabelPeak PEak queries, floating-point operations are uninterpreted
functions.
These answers are correct for the queries as written,
but probably not what their authors intended.

\subsection{RQ2 to RQ4: Routes, \llm Choice, and Cost}
\label{subsec:rq234}

For RQ2,
\cref{tbl:final-routes} lists the answers per route.
\route{smtlib-model} produces the most, \RouteSmtlibModel,
followed by the unsat answers of \route{hint} with hints (\RouteHintUnsat)
and \route{lean-model} (\RouteLeanModel).
Of the \ResolvedQueries answers, \AnswersNoLean need no \lean:
\cvcfive checks every assertion under the candidate model,
proves every hint,
reports sat on the query with the hints,
or decides the query without a hint.
Another \AnswersPartLean need \lean for a part of the query.
In \HintWithLean of the unsat answers of \route{hint},
\lean proves at least one hint,
and in \ModelWithLean of the \route{smtlib-model} answers,
it proves the assertions that \cvcfive does not check.
The other \AnswersAllLean answers,
on the \route{lean-model} and \route{lean-refutation} routes,
are proved entirely in \lean.
In total, \LeanAnswers answers (\LeanAnswersPercent) depend on a \lean proof.

\begin{table}[t]
\centering
\caption{Accepted Answers per Route on the Benchmark Set
(within \AgentMinutes Minutes)}
\label{tbl:final-routes}
\footnotesize
\begin{tabular}{@{}lrrr@{}}
\toprule
Route & Answers & Median Minutes & Mean Minutes \\
\midrule
\route{smtlib-model} & \RouteSmtlibModel & 1.5 & 2.5 \\
\route{hint} (unsat, with hints) & \RouteHintUnsat & 3.6 & 4.6 \\
\route{lean-model} & \RouteLeanModel & 7.9 & 8.4 \\
\route{hint} (no hints) & \SolverAlone & 0.3 & 1.0 \\
\route{hint} (sat, with hints) & \RouteHintSat & 4.9 & 6.0 \\
\route{lean-refutation} & \RouteLeanRefutation & 2.1 & 2.2 \\
\bottomrule
\end{tabular}
\end{table}
For RQ3,
we run \sonnet
on \LlmSubset queries drawn at random from the benchmark set with a fixed
seed, under the same configuration as \gptsol,
each \llm at its default reasoning effort.
\Cref{tbl:llms} compares it with \gptsol on the same queries.
\gptsol resolves \LlmGpt queries and \sonnet \LlmSonnet.
Every query that \sonnet resolves, \gptsol resolves as well;
\gptsol alone resolves \LlmGptOnly,
and \LlmNone remain unresolved.
The two \llms also choose different routes:
\sonnet gives \LlmSonnetLean of its \LlmSonnet answers
on the \route{lean-refutation} and \route{lean-model} routes,
and \gptsol \LlmGptLean of \LlmGpt.

\begin{table}[t]
\centering
\caption{Queries Resolved per \llm and Route on \LlmSubset Random Queries of the
Benchmark Set (within \AgentMinutes Minutes), and the Cost of the Runs at List
Prices}
\label{tbl:llms}
\footnotesize
\setlength{\tabcolsep}{3pt}
\begin{tabular}{@{}lrrrrrr@{}}
\toprule
\llm & Resolved & \route{hint} & \route{smtlib-model} &
\route{lean-refutation} & \route{lean-model} & Cost \\
\midrule
\gptsol & \LlmGpt & 32 & 41 & 3 & 15 & \$26.97 \\
\sonnet & \LlmSonnet & 14 & 27 & 9 & 21 & \$81.35 \\
\bottomrule
\end{tabular}
\end{table}
For RQ4,
a resolved query takes a median of \ResolvedMedian minutes (mean \ResolvedMean,
90th percentile \ResolvedNinety) and \ResolvedMedianTurns \llm turns;
\ResolvedInFive of the \ResolvedQueries are resolved within five minutes.
In total, \proj spends \AgentHours hours on the \FinalQueries queries.
The runs send \TokenRequests requests with \TokensIn\,million
input tokens, of which a perfect cache would read \TokensRead\,million,
and receive \TokensOut\,million output tokens.
At list prices, this costs \CostTotal in total, or \CostPerQuery per query and
\CostPerResolved per resolved query.\footnote{Prices of \gptsol per million
tokens on November 30, 2026: \PriceInput for input, \PriceCached for cached input,
and \PriceOutput for output.
We assume perfect prompt caching within each run:
the part of a request's input that the previous request of the same run already
contained is charged as cached input, and the rest as input.
Cache writes are not charged extra.}

\subsection{Threats to Validity}
\label{subsec:threats}

\myparagraphTwo{Internal Validity}
The translator is trusted,
and a translation error could produce a wrong answer on the routes that use \lean.
We mitigate this risk with the validation in \cref{subsec:translator}.
The \route{smtlib-model} route and the sat answers of the \route{hint} route
rely on \cvcfive.
As a cross-check, we ran \zthree on these answers with the original files.
It confirms every assertion that \cvcfive checked
in \ZModelsFull of the \ZModels models and refutes none.
In \ZModelsPart models it leaves some of these assertions undecided
after 120 seconds each,
and it cannot read the other \ZModelsUnread,
which use the sets and tuples of \cvcfive.
It also confirms all \ZHintSat sat answers of the \route{hint} route that
have hints.
On the \SolverAloneSat sat answers without hints,
\zthree answers sat itself on \ZAloneOwn query,
confirms a model that \cvcfive produces on \ZAloneModel,
and cannot read the model on the other \ZAloneUnread.
\llm output varies from run to run,
so results on a single run may differ from a repeated run.

\myparagraphTwo{External Validity}
Hardness depends on solver versions and on the time limit,
and we exclude floating-point and string logics
and the queries that the translator cannot handle.
Public benchmarks may appear in an \llm's training data.
We blind each query by removing comments, status,
and file names,
but blinding cannot remove such exposure.
We sample with a fixed seed and report every sampled query to avoid selecting
favorable cases.

\section{Related Work}
\label{sec:related-work}

\myparagraphTwo{\smt Solvers in Proof Assistants}
\sledgehammer~\cite{sledgehammer} and \leansmt~\cite{lean-smt} dispatch proof
goals from a proof assistant to \smt solvers.
\proj works in the opposite direction:
it starts from an \smt query that the solver cannot decide
and uses \lean to resolve it.
Proof formats such as \alethe~\cite{alethe} make a solver's own reasoning
checkable,
whereas \proj supplies reasoning that the solver did not find.

\myparagraphTwo{\llms with Automated Reasoners}
\laurel~\cite{laurel} uses an \llm to generate assertions
that help \dafny verify programs,
and \lemur~\cite{lemur} combines \llm-proposed program invariants with automated
reasoners under a sound calculus.
\llmfourind~\cite{llm4ind} asks an \llm for auxiliary lemmas for constraints
with inductive definitions and delegates their proofs to \cvcfive.
In these designs, the automated reasoner must discharge what the \llm proposes.
\proj can instead prove a proposed hint in \lean when the solver cannot,
and it also resolves satisfiable queries, with hints that need no proof
and with candidate models that the solver or \lean checks.
Takhar \etal~\cite{nlunsat} study \llm-assisted unsatisfiability proofs for \smt
with oracles and natural language.

\myparagraphTwo{\llms for Theorem Proving}
Systems such as DeepSeek-Prover-V2~\cite{deepseek-prover} generate \lean proofs
for mathematical theorems.
\trivet~\cite{trivet} applies an \llm agent
and \lean to \llvm translation validation.
\proj targets general \smt queries,
where the statement must first be derived faithfully from the query,
the answer is unknown in advance,
and solver feedback can guide the proof.

\myparagraphTwo{Improving \smt Solving}
Solver-side techniques add induction~\cite{smt-induction}
and abduction~\cite{abduction},
and algorithm selection such as \machsmt~\cite{machsmt} picks a suitable solver
for a query.
\proj is complementary,
since it starts where the configured solvers have failed
and uses them as tools throughout.

\section{Conclusion}
\label{sec:conclusion}

We presented \proj,
which resolves solver-hard \smt queries by combining the solver, an \llm,
and \lean without trusting the \llm.
The \llm proposes hints, candidate models, and proofs,
the solver tests and checks them,
and \lean proves only what the solver cannot.
Four certification routes cover both satisfiable and unsatisfiable answers,
and a judge accepts a \lean proof only after replaying it in the \lean
kernel.
On \FinalQueries solver-hard queries, \proj resolves \ResolvedQueries,
and a portfolio of four solvers decides \SolverUnion with the same time limit.
Future work includes exact \lean semantics for floating-point
and string theories,
and reusing proved hints across queries.

\bibliographystyle{splncs04}
\bibliography{references}

@inproceedings{z3,
  author    = {Leonardo de Moura and Nikolaj Bj{\o}rner},
  title     = {{Z3}: An Efficient {SMT} Solver},
  booktitle = {Proceedings of the 14th International Conference on Tools and Algorithms for the Construction and Analysis of Systems (TACAS)},
  series    = {Lecture Notes in Computer Science},
  volume    = {4963},
  pages     = {337--340},
  year      = {2008},
  publisher = {Springer},
  doi       = {10.1007/978-3-540-78800-3_24},
}

@inproceedings{cvc5,
  author    = {Haniel Barbosa and Clark W. Barrett and Martin Brain and
               Gereon Kremer and Hanna Lachnitt and Makai Mann and
               Abdalrhman Mohamed and Mudathir Mohamed and Aina Niemetz and
               Andres N{\"o}tzli and Alex Ozdemir and Mathias Preiner and
               Andrew Reynolds and Ying Sheng and Cesare Tinelli and
               Yoni Zohar},
  title     = {{cvc5}: A Versatile and Industrial-Strength {SMT} Solver},
  booktitle = {Proceedings of the 28th International Conference on Tools and Algorithms for the Construction and Analysis of Systems (TACAS)},
  series    = {Lecture Notes in Computer Science},
  volume    = {13243},
  pages     = {415--442},
  year      = {2022},
  publisher = {Springer},
  doi       = {10.1007/978-3-030-99524-9_24},
}

@inproceedings{bitwuzla,
  author    = {Aina Niemetz and Mathias Preiner},
  title     = {Bitwuzla},
  booktitle = {Proceedings of the 35th International Conference on Computer Aided Verification (CAV)},
  series    = {Lecture Notes in Computer Science},
  volume    = {13965},
  pages     = {3--17},
  year      = {2023},
  publisher = {Springer},
  doi       = {10.1007/978-3-031-37703-7_1},
}

@inproceedings{vampire,
  author    = {Laura Kov{\'a}cs and Andrei Voronkov},
  title     = {First-Order Theorem Proving and {Vampire}},
  booktitle = {Proceedings of the 25th International Conference on Computer Aided Verification (CAV)},
  series    = {Lecture Notes in Computer Science},
  volume    = {8044},
  pages     = {1--35},
  year      = {2013},
  publisher = {Springer},
  doi       = {10.1007/978-3-642-39799-8_1},
}

@techreport{smtlib,
  author      = {Clark Barrett and Pascal Fontaine and Cesare Tinelli},
  title       = {The {SMT-LIB} Standard: Version 2.6},
  institution = {Department of Computer Science, The University of Iowa},
  year        = {2017},
}

@misc{smtlib2025,
  author       = {{SMT-LIB Initiative}},
  title        = {{SMT-LIB} Benchmarks, Release 2025, Non-Incremental},
  howpublished = {Zenodo, \url{https://doi.org/10.5281/zenodo.16740866}},
  year         = {2025},
}

@misc{smtcomp,
  author       = {{SMT-COMP Organizers}},
  title        = {The International Satisfiability Modulo Theories Competition ({SMT-COMP})},
  howpublished = {\url{https://smt-comp.github.io}},
  note         = {Accessed: 2026-11-23},
  year         = {2026},
}

@misc{comparator,
  author       = {{The Lean Developers}},
  title        = {Comparator: A Trustworthy Judge for {Lean} Proofs},
  howpublished = {\url{https://github.com/leanprover/comparator}},
  note         = {Merged into Lean v4.35.0 as \texttt{lake comparator}. Accessed: 2026-11-23},
  year         = {2026},
}

@inproceedings{lean4,
  author    = {Leonardo de Moura and Sebastian Ullrich},
  title     = {The {Lean} 4 Theorem Prover and Programming Language},
  booktitle = {Proceedings of the 28th International Conference on Automated Deduction (CADE)},
  series    = {Lecture Notes in Computer Science},
  volume    = {12699},
  pages     = {625--635},
  year      = {2021},
  publisher = {Springer},
  doi       = {10.1007/978-3-030-79876-5_37},
}

@inproceedings{mathlib,
  author    = {The mathlib Community},
  title     = {The {Lean} Mathematical Library},
  booktitle = {Proceedings of the 9th ACM SIGPLAN International Conference on Certified Programs and Proofs (CPP)},
  pages     = {367--381},
  year      = {2020},
  publisher = {Association for Computing Machinery},
  doi       = {10.1145/3372885.3373824},
}

@inproceedings{lean-smt,
  author    = {Abdalrhman Mohamed and Tomaz Mascarenhas and Harun Khan and
               Haniel Barbosa and Andrew Reynolds and Yicheng Qian and
               Cesare Tinelli and Clark Barrett},
  title     = {{Lean-SMT}: An {SMT} Tactic for Discharging Proof Goals in {Lean}},
  booktitle = {Proceedings of the 37th International Conference on Computer Aided Verification (CAV)},
  year      = {2025},
  publisher = {Springer},
}

@article{sledgehammer,
  author    = {Jasmin Christian Blanchette and Sascha B{\"o}hme and Lawrence C. Paulson},
  title     = {Extending {Sledgehammer} with {SMT} Solvers},
  journal   = {Journal of Automated Reasoning},
  volume    = {51},
  number    = {1},
  pages     = {109--128},
  year      = {2013},
  publisher = {Springer},
  doi       = {10.1007/s10817-013-9278-5},
}

@inproceedings{dafny,
  author    = {K. Rustan M. Leino},
  title     = {Dafny: An Automatic Program Verifier for Functional Correctness},
  booktitle = {Proceedings of the 16th International Conference on Logic for Programming, Artificial Intelligence, and Reasoning (LPAR)},
  series    = {Lecture Notes in Computer Science},
  volume    = {6445},
  pages     = {348--370},
  year      = {2010},
  publisher = {Springer},
  doi       = {10.1007/978-3-642-17511-4_20},
}

@inproceedings{mariposa,
  author    = {Yi Zhou and Jay Bosamiya and Yoshiki Takashima and
               Jessica Li and Marijn Heule and Bryan Parno},
  title     = {Mariposa: Measuring {SMT} Instability in Automated Program Verification},
  booktitle = {Proceedings of the 23rd Conference on Formal Methods in Computer-Aided Design (FMCAD)},
  pages     = {178--188},
  year      = {2023},
  publisher = {TU Wien Academic Press},
  doi       = {10.34727/2023/isbn.978-3-85448-060-0_26},
}

@inproceedings{machsmt,
  author    = {Joseph Scott and Aina Niemetz and Mathias Preiner and
               Saeed Nejati and Vijay Ganesh},
  title     = {{MachSMT}: A Machine Learning-Based Algorithm Selector for {SMT} Solvers},
  booktitle = {Proceedings of the 27th International Conference on Tools and Algorithms for the Construction and Analysis of Systems (TACAS)},
  series    = {Lecture Notes in Computer Science},
  volume    = {12652},
  pages     = {303--325},
  year      = {2021},
  publisher = {Springer},
  doi       = {10.1007/978-3-030-72013-1_16},
}

@inproceedings{zelkova,
  author    = {John Backes and Pauline Bolignano and Byron Cook and
               Catherine Dodge and Andrew Gacek and Kasper Luckow and
               Neha Rungta and Oksana Tkachuk and Carsten Varming},
  title     = {Semantic-Based Automated Reasoning for {AWS} Access Policies Using {SMT}},
  booktitle = {Proceedings of the 18th Conference on Formal Methods in Computer-Aided Design (FMCAD)},
  pages     = {1--9},
  year      = {2018},
  publisher = {IEEE},
  doi       = {10.23919/FMCAD.2018.8602994},
}

@inproceedings{aws-authz,
  author    = {Aleks Chakarov and Jaco Geldenhuys and Matthew Heck and
               Michael Hicks and Sam Huang and Georges-Axel Jaloyan and
               Anjali Joshi and K. Rustan M. Leino and Mikael Mayer and
               Sean McLaughlin and others},
  title     = {Formally Verified Cloud-Scale Authorization},
  booktitle = {Proceedings of the 47th IEEE/ACM International Conference on Software Engineering (ICSE)},
  year      = {2025},
  publisher = {IEEE/ACM},
}

@inproceedings{alethe,
  author    = {Hans-J{\"o}rg Schurr and Mathias Fleury and Haniel Barbosa and Pascal Fontaine},
  title     = {Alethe: Towards a Generic {SMT} Proof Format (extended abstract)},
  booktitle = {Proceedings of the Seventh Workshop on Proof eXchange for Theorem Proving (PxTP)},
  series    = {Electronic Proceedings in Theoretical Computer Science},
  volume    = {336},
  pages     = {49--54},
  year      = {2021},
  doi       = {10.4204/EPTCS.336.6},
}

@misc{deepseek-prover,
  author        = {Z. Z. Ren and others},
  title         = {{DeepSeek-Prover-V2}: Advancing Formal Mathematical Reasoning via Reinforcement Learning for Subgoal Decomposition},
  year          = {2025},
  eprint        = {2504.21801},
  archiveprefix = {arXiv},
  primaryclass  = {cs.AI},
  howpublished  = {arXiv preprint arXiv:2504.21801},
}

@article{laurel,
  author    = {Eric Mugnier and Emmanuel Anaya Gonzalez and Nadia Polikarpova and Ranjit Jhala and Yuanyuan Zhou},
  title     = {Laurel: Unblocking Automated Verification with Large Language Models},
  journal   = {Proceedings of the ACM on Programming Languages},
  volume    = {9},
  number    = {OOPSLA1},
  articleno = {60},
  pages     = {1519--1545},
  year      = {2025},
  publisher = {Association for Computing Machinery},
  doi       = {10.1145/3720499},
}

@inproceedings{lemur,
  author    = {Haoze Wu and Clark Barrett and Nina Narodytska},
  title     = {Lemur: Integrating Large Language Models in Automated Program Verification},
  booktitle = {Proceedings of the Twelfth International Conference on Learning Representations (ICLR)},
  year      = {2024},
}

@inproceedings{llm4ind,
  author    = {Weizhi Feng and Shidong Shen and Jiaxiang Liu and Taolue Chen and Fu Song and Zhilin Wu},
  title     = {Can {LLM} Aid in Solving Constraints with Inductive Definitions?},
  booktitle = {Proceedings of the 26th International Symposium on Formal Methods (FM)},
  series    = {Lecture Notes in Computer Science},
  volume    = {16557},
  pages     = {111--132},
  year      = {2026},
  publisher = {Springer},
}

@article{nlunsat,
  author    = {Gourav Takhar and Sumit Lahiri and Pankaj Kumar Kalita and Subhajit Roy},
  title     = {{LLM}-Assisted Unsatisfiability Proofs for Satisfiability Modulo Theories, Oracles, and Natural Language},
  journal   = {Proceedings of the ACM on Programming Languages},
  volume    = {10},
  number    = {OOPSLA2},
  year      = {2026},
  publisher = {Association for Computing Machinery},
}

@misc{trivet,
  author        = {Chunhao Liao and Hongxu Xu and Xintong Zhou and Yizhou Zhang and Chengnian Sun},
  title         = {{LLVM} Translation Validation Automated with Large Language Models and {Lean}},
  howpublished  = {arXiv preprint arXiv:2609.19583},
  year          = {2026},
  eprint        = {2609.19583},
  archiveprefix = {arXiv},
  primaryclass  = {cs.PL},
}

@inproceedings{alive2,
  author    = {Nuno P. Lopes and Juneyoung Lee and Chung-Kil Hur and Zhengyang Liu and John Regehr},
  title     = {Alive2: Bounded Translation Validation for {LLVM}},
  booktitle = {Proceedings of the 42nd ACM SIGPLAN International Conference on Programming Language Design and Implementation (PLDI)},
  pages     = {65--79},
  year      = {2021},
  publisher = {Association for Computing Machinery},
  doi       = {10.1145/3453483.3454030},
}

@inproceedings{abduction,
  author    = {Andrew Reynolds and Haniel Barbosa and Daniel Larraz and Cesare Tinelli},
  title     = {Scalable Algorithms for Abduction via Enumerative Syntax-Guided Synthesis},
  booktitle = {Proceedings of the 10th International Joint Conference on Automated Reasoning (IJCAR)},
  pages     = {141--160},
  year      = {2020},
  publisher = {Springer},
  doi       = {10.1007/978-3-030-51074-9_9},
}

@inproceedings{smt-induction,
  author    = {Andrew Reynolds and Viktor Kuncak},
  title     = {Induction for {SMT} Solvers},
  booktitle = {Proceedings of the 16th International Conference on Verification, Model Checking, and Abstract Interpretation (VMCAI)},
  series    = {Lecture Notes in Computer Science},
  volume    = {8931},
  pages     = {80--98},
  year      = {2015},
  publisher = {Springer},
  doi       = {10.1007/978-3-662-46081-8_5},
}

@article{dpllt,
  author    = {Robert Nieuwenhuis and Albert Oliveras and Cesare Tinelli},
  title     = {Solving {SAT} and {SAT} Modulo Theories: From an Abstract {Davis--Putnam--Logemann--Loveland} Procedure to {DPLL($T$)}},
  journal   = {Journal of the ACM},
  volume    = {53},
  number    = {6},
  pages     = {937--977},
  year      = {2006},
  doi       = {10.1145/1217856.1217859},
}

@inproceedings{ematching,
  author    = {Leonardo de Moura and Nikolaj Bj{\o}rner},
  title     = {Efficient {E}-Matching for {SMT} Solvers},
  booktitle = {Proceedings of the 21st International Conference on Automated Deduction (CADE)},
  series    = {Lecture Notes in Computer Science},
  volume    = {4603},
  pages     = {183--198},
  year      = {2007},
  publisher = {Springer},
  doi       = {10.1007/978-3-540-73595-3_13},
}

@inproceedings{mbqi,
  author    = {Yeting Ge and Leonardo de Moura},
  title     = {Complete Instantiation for Quantified Formulas in Satisfiability Modulo Theories},
  booktitle = {Proceedings of the 21st International Conference on Computer Aided Verification (CAV)},
  series    = {Lecture Notes in Computer Science},
  volume    = {5643},
  pages     = {306--320},
  year      = {2009},
  publisher = {Springer},
  doi       = {10.1007/978-3-642-02658-4_25},
}

@mastersthesis{reflection,
  author = {Johannes Schoisswohl},
  title  = {Automated Induction by Reflection},
  school = {TU Wien},
  type   = {Diploma thesis},
  year   = {2020},
  doi    = {10.34726/hss.2020.75342},
}

\end{document}